%% file: main_JFM.tex
\documentclass[]{JFM-FLM_Au}

\usepackage{graphicx}
\usepackage{dcolumn}
\usepackage{bm}
\usepackage{import}

\lefttitle{Stefano Brizzolara et al.}
\righttitle{Journal of Fluid Mechanics}

\title{Slip velocity of finite-size fibers in turbulence}

\author{Stefano Brizzolara\aff{1}, Helena Schreder\aff{1}, Tristan Auregan\aff{2}, \and Michelle H. DiBenedetto\aff{1}}

\affiliation{\aff{1}Department of Mechanical and Aerospace Engineering, Princeton University, Princeton, NJ 08544, USA
\aff{2}Philippe Meyer Institute, LPENS, Physics Department, ENS-PSL}

\corresau{Stefano Brizzolara, s.brizzolara@princeton.edu}

\begin{document}
\maketitle

\input{sections/abstract}


\input{sections/introduction}
\input{sections/theory}
\input{sections/numerical_methods}
\input{sections/results_and_discussion}

\input{sections/conclusions}
\input{sections/appendices}

\bibliographystyle{jfm}
\bibliography{biobliography}

\end{document}

%% file: sections/abstract.tex
\begin{abstract}
We investigate the local slip velocity of rigid, inertialess slender fibers described by slender-body theory (SBT) in homogeneous isotropic turbulence. Although the total hydrodynamic force and torque vanish, SBT fibers cannot follow the fluid locally because their rigid-body motion cannot reproduce the nonlinear velocity variations along their centerline. We define the local slip velocity as the instantaneous difference between the fiber and fluid velocities at the same location along the fiber axis. Under the random-alignment hypothesis, we derive analytical expressions for the longitudinal and transverse slip variances in terms of second-order velocity structure functions. For fibers extending into the inertial range, these expressions predict that the slip variance scales with the $2/3$ power of fiber length and determine its transverse and longitudinal profiles along the fiber axis. This scaling implies that the assumption of small slip Reynolds number, required for the local linear drag approximation of SBT to hold, will eventually fail as rod fiber length increases at fixed diameter. We further show that the distributed transverse load associated with this slip produces a finite internal bending moment even in the rigid-fiber limit; we derive its mean-square profile and predict the corresponding inertial-range scaling. Direct numerical simulations of inertial-range SBT fibers confirm the predicted scalings and spatial profiles of both slip-velocity variances and the mean-squared bending moment.
\end{abstract}

%% file: sections/introduction.tex
\section{Introduction}

Elongated particles are encountered in a wide variety of natural and industrial flows, including atmospheric aerosols \citep{chen2023long}, planktonic organisms \citep{arguedas2022elongation}, textile and plastic fibers \citep{suaria2020microfibers,parrella2024impact}, and papermaking suspensions \citep{lundell2011fluid}. Their transport differs fundamentally from that of spherical particles because their orientation couples to the spatial structure of the surrounding flow \citep{voth2017anisotropic}. In turbulence, this coupling influences particle rotation, dispersion, preferential orientation, and hydrodynamic loading. These effects become particularly important when the particle length is comparable to or larger than the dissipative scales, such that different portions of the same particle simultaneously experience substantially different fluid velocities \citep{voth2017anisotropic}.

The dynamics of sufficiently small anisotropic particles are commonly described using the theory of \citet{jeffery1922motion}, in which the undisturbed fluid velocity is expanded linearly around the particle center. In this limit, the particle samples a single local velocity gradient, and its center translates with the local fluid velocity when translational inertia and external forces are negligible. This approximation is no longer appropriate when the particle length is not small compared with the scale over which the fluid velocity varies. In particular, a fiber whose length lies within the inertial range of turbulence experiences velocity differences of order of the turbulent increment across its length \citep{parsa2014inertial,pujara2019scale,brizzolara2021fiber,de2025rigid}, and its motion must therefore be determined from the velocity field sampled non-locally along its centerline.

Slender-body theory (SBT) provides a natural framework for describing this finite-length regime. Classical formulations exploit the small ratio of the fiber diameter to length to relate the force per unit length exerted by the fluid to the relative motion between the fiber and the undisturbed flow \citep{batchelor1970slender,cox1970motion}. For a rigid, neutrally buoyant, and inertia-free fiber, the conditions of zero total hydrodynamic force and torque determine its translational and rotational velocities from spatial moments of the fluid velocity along the fiber. In the leading-order formulation used by \citet{shin2005rotational}, the center-of-mass velocity is related to the zeroth moment of the sampled velocity over the fiber length, whereas the tumbling velocity is determined by its first moment. Consequently, the motion of a long fiber represents an anisotropic spatially filtered response to the surrounding flow.

\begin{figure*}
\centering
\includegraphics[width=1\textwidth]{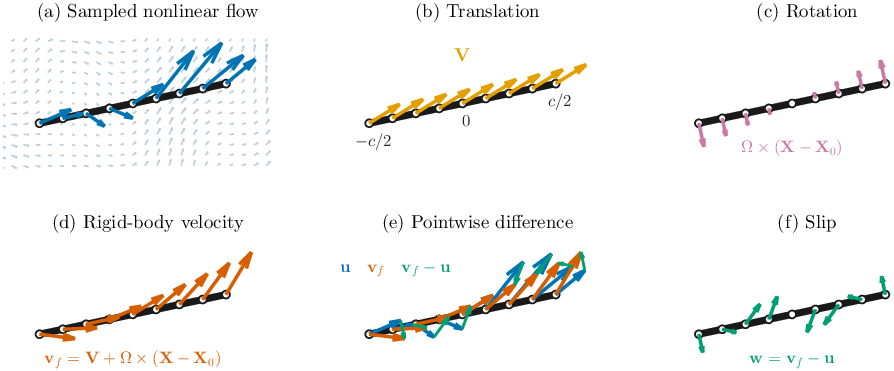}
\caption{Illustration of the local slip velocity components as defined in equation~\eqref{eq:intro_slip}; (a) non-linear flow sampled by a slender fiber, (b) translational component, (c) rotational component, (d) total rigid body motion (translation plus rotation), (e) point-wise velocity difference, (f) local slip velocity experienced at the scale of the fiber diameter.}
\label{fig:illustrative}
\end{figure*}

An important consequence of this non-local response is that the absence of particle inertia does not imply the absence of fiber-fluid slip. Force-free and torque-free conditions require only that the force and torque, integrated over the entire fiber, vanish. The local hydrodynamic force per unit length, and therefore the local velocity difference that generates it, can remain nonzero. A rigid fiber can reproduce only translation and rotation, whereas the fluid velocity sampled along its centerline generally exhibits nonlinear spatial variations that cannot be represented as the velocity imposed by the rigid-body motion. In this framework, the instantaneous local slip can therefore be defined as:
\begin{equation}
\boldsymbol{w}(s,t) =
\boldsymbol{V}(t) + \boldsymbol{\Omega}(t) \times \left[ \boldsymbol{X}(s,t)-\boldsymbol{X}_{0}(t) \right] - \boldsymbol{u}\left(\boldsymbol{X}(s,t),t\right),
\label{eq:intro_slip}
\end{equation}
where $\boldsymbol{V}$ and $\boldsymbol{\Omega}$ are the translational and angular velocities of the fiber, respectively, and $s$ denotes the coordinate along its centerline $\boldsymbol{X}$ with respect to the fiber center $\boldsymbol{X}_0$. This entity, described qualitatively for a fiber in a non-linear, two-dimensional flow in figure \ref{fig:illustrative}, quantifies the mismatch between the rigid-body motion determined by the global force and torque balances and the local turbulent velocity experienced by each fiber element.

Local slip matters for both the physical interpretation and the applicability of SBT. It determines the distributed hydrodynamic loading along the body and is therefore related to the forces responsible for fiber internal stress and eventual fragmentation. Notably, the slender-body closure is based on a locally viscous description of the flow around the fiber cross-section. A natural diagnostic of this assumption is therefore the Reynolds number based on the fiber diameter $d$ and the local slip,
\begin{equation}
Re_{d}(s,t)=\frac{d|\boldsymbol{w}(s,t)|}{\nu}.
\label{eq:intro_localRe}
\end{equation}
Even when the fiber translational Stokes number is negligible, the increase of velocity differences with fiber length may cause the local slip, and hence $Re_d$, to become appreciable. Establishing how the slip depends on fiber length is thus necessary to determine the range of diameters over which an inertia-free slender-body description remains self-consistent.

To the best of our knowledge, previous studies of long fibers in turbulence have primarily focused on their translational and rotational dynamics, without considering slip. \citet{shin2005rotational} investigated the rotational and translational dispersion of inertia-free fibers in isotropic turbulence and demonstrated that fiber motion is attenuated due to spatial averaging along the body. \citet{parsa2014inertial} subsequently showed that the tumbling of rods whose lengths lie in the turbulent inertial range exhibits scale-dependent behavior related to velocity increments across the rod. Direct numerical simulations by \citet{pujara2019scale} further examined the transition from dissipation-range to inertial-range dynamics, including alignment with coarse-grained strain and vorticity, tumbling, and stretching, and found inertial-range scaling of second-order rotational statistics, together with anomalous behavior of higher-order moments. These works established that the dynamics of long SBT fibers are governed by turbulent motions on scales comparable to their length, but they did not characterize the local velocity mismatch that remains after the translational and rotational motion of the fiber has been removed.

Slip velocities of elongated particles have been considered in other contexts. For example, \citet{zhao2014slip} studied the slip statistics of inertial prolate spheroids in a turbulent channel flow and quantified the effects of aspect ratio, Stokes number, and wall-distance. In that case, however, slip was treated as a particle-scale translational quantity, and the particles possessed finite inertia. This definition differs from the instantaneous centerline-resolved slip of an inertia-free finite-length fiber, for which the rotational contribution to the local material-point velocity is essential. Thus, despite the extensive literature on the translation and rotation of anisotropic particles, the spatial distribution and scale dependence of the local slip along an inertialess slender fiber remain unexplored.

The significance of finite length even in the complete absence of inertia has also been highlighted recently by \citet{schreder2025preferential}. Using SBT for simulating long, inertia-free rods in a steady two-dimensional cellular flow, the authors demonstrated that the combination of finite length, anisotropic shape, and spatial nonlinearity of the flow can produce preferential sampling. They additionally observed the emergence of chaotic particle trajectories as the rod length was increased. These results show that a finite-length inertia-free particle cannot, in general, be regarded as a passive tracer with an additional degree of freedom in orientation: its nonlocal interaction with the velocity field can alter even its translational trajectory, thereby inducing behavior similar to that of finite-inertia particles. The local slip studied here directly measures this nonlocal mismatch between rigid-body kinematics and spatially varying fluid motion.

In the present work, we define and characterize the instantaneous local slip velocity of SBT fibers (rigid, inertia-free slender fibers) in homogeneous isotropic turbulence theoretically and numerically. We decompose the slip into components parallel and perpendicular to the fiber axis and derive their second-order statistics directly from longitudinal and transverse fluid velocity structure functions. Furthermore, we demonstrate that, in the rigid fiber limit, the transverse slip velocity can be employed to derive an expression for the bending moment in the fiber. The resulting formulation shows that the fiber slip is an integrated measure of turbulent velocity differences over all separations smaller than the fiber length.

%% file: sections/theory.tex
\section{Theory}
\label{sec:theory}

We consider a straight, rigid, slender, and inertialess fiber of length $c$. The coordinates of its centerline are given by:
\begin{equation}
\boldsymbol{X}(s,t)=\boldsymbol{X}_{0}(t)+s\boldsymbol{p}(t),\qquad -\frac{c}{2}\leq s\leq\frac{c}{2},
\label{eq:centerline}
\end{equation}
where $\boldsymbol{X}_{0}$ is the fiber center and $\boldsymbol{p}$ is a unit vector defining its orientation. The fluid velocity sampled along the fiber centerline (illustrated in figure~\ref{fig:illustrative}, panel (a)) is denoted by
\begin{equation}
\boldsymbol{u}(s,t)=\boldsymbol{u}\left(
\boldsymbol{X}_{0}+s\boldsymbol{p},t\right).
\end{equation}
For convenience, we introduce the arc-length average with an overbar, namely:
\begin{equation}
\label{eq:theory_lineFilter}
\overline{g}=\frac{1}{c}\int_{-c/2}^{c/2}g(s){\rm d}s .
\end{equation}
According to SBT, the force- and torque-free conditions yield \citep{olson1998motion,shin2005rotational}:
\begin{equation}
\boldsymbol{V} =\overline{\boldsymbol{u}} = \frac{1}{c}\int_{-c/2}^{c/2} \boldsymbol{u}(s){\rm d}s,
\qquad
\dot{\boldsymbol{p}} = \frac{12}{c^2} \, \overline{s\,\boldsymbol{u}_{\perp}(s)} = \frac{12}{c^{3}} \int_{-c/2}^{c/2}
s\boldsymbol{u}_{\perp}(s) \, {\rm d}s ,
\label{eq:theory_fiberMotion}
\end{equation}
where $\boldsymbol{u}_{\perp} = \boldsymbol{u} - \left( \boldsymbol{u} \cdot \boldsymbol{p} 
\right)\boldsymbol{p}$ is the component of the velocity orthogonal to the fiber orientation. The local fiber velocity is determined by its rigid body motion (illustrated in figure~\ref{fig:illustrative}, panel (d)), namely:
\begin{equation}
\boldsymbol{v}(s) = \boldsymbol{V}+s\dot{\boldsymbol{p}}.
\end{equation}
We define the local slip as the difference between the fiber and fluid velocities at the same position (illustrated in panel (e) of figure~\ref{fig:illustrative}):
\begin{equation}
\boldsymbol{w}(s)=\boldsymbol{v}(s)-\boldsymbol{u}(s).
\end{equation}
Substitution of equation~\eqref{eq:theory_fiberMotion} gives
\begin{equation}
\boldsymbol{w}(s)
=
\overline{\boldsymbol{u}(s)}
+
s\,\frac{12}
{c^2} \,\overline{s\boldsymbol{u}_{\perp}(s)}
-
\boldsymbol{u}(s).
\label{eq:theory_localSlip}
\end{equation}
The total slip is the residual between the velocity field sampled along the fiber and the rigid-body translation and rotation selected by the global force and torque balances; this equation is essentially a simplified version of equation~\eqref{eq:intro_slip} for a straight rigid fiber. We decompose it into its longitudinal and transverse components, namely the projection on the fiber orientation $\boldsymbol{p}$ and a transverse direction orthogonal to $\boldsymbol{p}$, respectively:
\begin{equation}
w_{\parallel}(s) = \boldsymbol{w}(s)\cdot\boldsymbol{p} = \overline{u_{\parallel}}-u_{\parallel}(s),
\label{eq:theory_longitudinalSlip}
\end{equation}
\begin{equation}
\boldsymbol{w}_{\perp}(s) = \boldsymbol{w}(s)-w_{\parallel}(s) \, \boldsymbol{p} =
 \overline{\boldsymbol{u}_{\perp}} - \boldsymbol{u}_{\perp} + s\,\frac{12}
{c^2} \,\overline{s\boldsymbol{u}_{\perp}(s)}
\label{eq:theory_transverseSlip}
\end{equation}
where, for the parallel component we have $\overline{u_{\parallel}} = \overline{\boldsymbol{u}}\cdot\boldsymbol{p}$ and $u_{\parallel} = \boldsymbol{u}\cdot\boldsymbol{p}$, and for the transverse component we have $\overline{\boldsymbol{u}_{\perp}} = \overline{\boldsymbol{u}}-\overline{u_{\parallel}}\boldsymbol{p}$ and $\boldsymbol{u}_{\perp} = \boldsymbol{u}-u_{\parallel}\boldsymbol{p}$. We see that rotation appears only in the transverse component and does not contribute to the longitudinal slip velocity.

\subsection{Variance of the transverse and longitudinal slip velocities}

In this section, we compute the statistical properties of the local slip velocity, namely the local velocity defined in equations~\eqref{eq:theory_longitudinalSlip} and \eqref{eq:theory_transverseSlip}. We now consider fibers in a stationary, homogeneous, and isotropic turbulent flow. In this context, it is appropriate to analyze the statistical properties of the transverse and longitudinal slip velocity components, starting from their local statistics. The local variance is defined by:
\begin{equation}
\left\langle
\overline{w_{\parallel}^{2}} \right\rangle = \left\langle
\overline{ {\left[ \boldsymbol{w}(s)\cdot\boldsymbol{p} \right]}^{2}}
\right\rangle,
\qquad
\left\langle
\overline{w_{\perp}^{2}}
\right\rangle = \left\langle
\overline{| \boldsymbol{w}(s)-w_{\parallel}(s) \, \boldsymbol{p}|^{2}}
\right\rangle
\label{eq:theory_slipVariances}
\end{equation}
where $\langle\cdot\rangle$ denotes an ensemble average, the overbar denotes the average over the fiber length as defined in equation~\eqref{eq:theory_lineFilter}, and $|\cdot|$ indicates the Euclidean norm. We call this variance \textit{local}, as it is the variance of the slip velocity that the fiber experiences at the scale of its diameter. Using homogeneity and the relation between the pair correlation and the structure function, equations~\eqref{eq:theory_slipVariances} can be expressed in terms of the longitudinal second-order structure function,
$D_{\parallel}(r) = \left\langle \left[
\delta\boldsymbol{u}(r)
\cdot\boldsymbol{p} \right]^{2} \right\rangle$ ,
as
\begin{equation}
\left\langle
\overline{w_{\parallel}^{2}} \right\rangle=\frac{1}{c^{2}}\int_{0}^{c}(c-r)D_{\parallel}(r) \, dr,
\label{eq:theory_longitudinalSlipD}
\end{equation}
and, similarly, the second-order moment of the transverse slip can be expressed as:
\begin{equation}
\left\langle
\overline{w_{\perp}^{2}}
\right\rangle = \frac{2}{c^{4}} \int_{0}^{c}(c-r) \left(c^{2}-cr-r^{2} \right) D_{\perp}(r) \, dr ,
\label{eq:theory_transverseSlipD}
\end{equation}
where  $D_{\perp}(r) =  \left\langle |\delta\boldsymbol{u}(r) - 
\left[\delta\boldsymbol{u}(r)
\cdot\boldsymbol{p} \right]\boldsymbol{p} \,|^{2} \right\rangle$ is the total transverse second order structure function. The full derivation appears in Appendix \ref{sec:appLocalSlip}. In the inertial range of homogeneous, isotropic turbulence, Kolmogorov similarity predicts:
\begin{equation}
D_{\parallel}(r) = C_{2} \left( \varepsilon r \right)^{2/3}, \qquad D_{\perp}(r) = \frac{8}{3} C_{2} \left( \varepsilon r \right)^{2/3},
\label{eq:theory_Dboth}
\end{equation}
where $\varepsilon$ is the turbulent energy dissipation rate and $C_2$ is the Kolmogorov constant of the longitudinal second-order structure function. Substituting equations~\eqref{eq:theory_Dboth} into equations~\eqref{eq:theory_longitudinalSlipD} and \eqref{eq:theory_transverseSlipD} and integrating provides:
\begin{equation}
\left\langle
\overline{w_{\parallel}^{2}} \right\rangle = \frac{9}{40} C_{2} \left( \varepsilon c \right)^{2/3}, \qquad
\left\langle
\overline{w_{\perp}^{2}}
\right\rangle = \frac{12}{35} C_{2} \left( \varepsilon c \right)^{2/3}.
\label{eq:theory_slipVariancesK41}
\end{equation}
Note that the real value of the coefficient may differ from the theoretical prediction for two reasons. First, equations~\eqref{eq:theory_Dboth} are valid only for unbiased random sampling, while SBT fibers are known to preferentially align with the local coarse-grained strain and vorticity \citep{pujara2019scale}, which may bias the structure function coefficients. Second, the inertial range scaling is assumed to be true at any $s$ from $0$ to $c/2$, while for small $s$ in the dissipative range, steeper structure functions are expected \citep{sreenivasan1997phenomenology}. Nevertheless, regardless of the considered component, we expect the scaling for the slip velocity moments to be:
\begin{equation}
\frac{\left\langle
\overline{{|w_{\parallel,\perp}|}^{p}} \right\rangle}{u_{\eta}^p}
\sim
\left(
\frac{c}{\eta}
\right)^{p/3}
\label{eq:theory_slipMomentsK41mf},
\end{equation}
where $u_{\eta} = (\nu \epsilon)^{1/4}$ is the Kolmogorov velocity scale and $p$ is the moment order.

In addition to the overall slip-velocity moments (averaged over both the fiber length and the ensemble), we derive an expression for the distribution of these moments along the fiber abscissa $s$. This is useful for determining the point along the fiber at which the slip velocity is statistically higher. To do so, we consider the longitudinal and transverse components of the slip velocity, as given in equations~\eqref {eq:theory_longitudinalSlip} and \eqref{eq:theory_transverseSlip}, respectively. From these, we square and ensemble-average while retaining dependence on $s$. Assuming HIT, this leads to the following expression for the longitudinal component:
\begin{equation}
\label{eq:theory_longitudinalSlipProfileD}
\langle w_{\parallel}^2  \rangle =
\frac{1}{c}\int_{0}^{c/2+s}D_{\parallel}(r) \, dr + 
\frac{1}{c}\int_{0}^{c/2-s}D_{\parallel}(r) \, dr -
\frac{1}{c^2}\int_{0}^{c}(c-r)D_{\parallel}(r) \, dr,
\end{equation}
and for the transverse component:
\begin{equation}
\label{eq:theory_transverseSlipProfileD}
\begin{aligned}
\left\langle  w_{\perp}^2 \right\rangle ={} & \frac{1}{c} \left[ \int_{0}^{c/2+s} D_{\perp}(r)\,dr + \int_{0}^{c/2-s} D_{\perp}(r)\,dr \right] - \frac{1}{c^2} \int_{0}^{c} (c-r)\,D_{\perp}(r)\,dr \\
& + \frac{12s}{c^3} \left[ \int_{0}^{c/2+s} (s-r)\,D_{\perp}(r)\,dr \right. \left. + \int_{0}^{c/2-s} (s+r)\,D_{\perp}(r)\,dr \right] \\
& - \frac{12s^2}{c^6} \int_{0}^{c} (c-r) \left( c^2-2cr-2r^2 \right) D_{\perp}(r)\,dr .
\end{aligned}
\end{equation}
The total derivation can be found in Appendix~\ref{sec:appLocalSlipVariation}. Assuming random alignment, thus substituting the inertial range structure functions of equations~\eqref{eq:theory_Dboth}, and integrating, we obtain the following profiles for the second-order normalized moments:
\begin{equation}
\frac{\langle w_{\parallel}^2 \rangle}{\left\langle
\overline{w_{\parallel}^{2}} \right\rangle} = \frac{8}{3} \left[ \left(\frac{1}{2} + s^{\star} \right)^{5/3} + \left(\frac{1}{2} - s^{\star} \right)^{5/3} - \frac{3}{8} \right],
\label{eq:theory_longitudinalSlipProfile}
\end{equation}
\vspace{.2cm}
\begin{equation}
\begin{aligned}
\frac{\left\langle w_{\perp}^2 \right\rangle}{\left\langle
\overline{w_{\perp}^{2}} \right\rangle}
= & \frac{14}{3} \left[ \left(\frac{1}{2}+s^{\star}\right)^{5/3} + \left(\frac{1}{2}-s^{\star}\right)^{5/3}-\frac{3}{8}\right]
 + 56\,{s^{\star}}^2 \left[ \left(\frac{1}{2}+s^{\star}\right)^{5/3} + \left(\frac{1}{2}-s^{\star}\right)^{5/3} \right]\\
& + 35\,s^{\star} \left[ \left(\frac{1}{2}-s^{\star}\right)^{8/3} - \left(\frac{1}{2} + s^{\star}\right)^{8/3} \right] + 9\,{s^{\star}}^2 ,
\end{aligned}
\label{eq:theory_transverseSlipProfile}
\end{equation}
where $s^{\star} = s/c \in [-1/2,1/2]$ is the normalized abscissa. 

\subsection{Mean-squared bending moment}
\label{sec:bending_moment}
Besides determining the variances of the transverse and longitudinal slip velocities, which are relevant for understanding the fiber translational dynamics, the instantaneous transverse slip also determines the hydrodynamic forcing that leads to the generation of internal bending moment in the fiber. Indeed, although the SBT model constrains the fiber centerline to remain perfectly straight, this does not imply that the internal bending moment vanishes. The bending moment can instead be interpreted as the reaction required to enforce the rigidity constraint. Formally, this corresponds to the singular elastic limit \(EI\rightarrow\infty\), in which the curvature \(\kappa=|\boldsymbol M|/(EI)\) tends to zero while the bending moment $\boldsymbol M$ remains finite ($E$ is the elastic modulus, $I$ is the moment of inertia of the fiber section, so that $EI$ is the bending rigidity). Let \(\boldsymbol q_\perp(s)=-\xi_\perp\boldsymbol w_\perp(s)\) denote the distributed transverse hydrodynamic force per unit length, where $\xi_\perp$ is the transverse drag coefficient, a function of the aspect ratio and the fluid dynamics viscosity \citep{shin2005rotational,mazzino2026turbulence}. In the inertialess limit, the internal bending moment at \(s\) is obtained by taking the moment of the hydrodynamic load acting between that section and the free endpoint \citep{mazzino2026turbulence}:
\begin{equation}
\label{eq:theory_bendingMomentDef}
\boldsymbol M(s)
=
\int_s^{c/2}
(\sigma-s)\,
\boldsymbol p\times\boldsymbol q_\perp(\sigma)\,
{\rm d}\sigma
=
-\xi_\perp\boldsymbol p\times
\int_s^{c/2}
(\sigma-s)\boldsymbol w_\perp(\sigma)\,
{\rm d}\sigma .    
\end{equation}
This expression satisfies the zero-shear and zero-moment conditions at \(s=c/2\). Since the SBT load has zero total force and torque, the corresponding conditions at the opposite endpoint are also automatically satisfied. Substituting the transverse slip of equation~\eqref{eq:theory_transverseSlip} and rearranging the spatial integrals gives
\begin{equation}
\label{eq:theory_bendingMomentHs}
\boldsymbol M(s)
=
-\xi_\perp\boldsymbol p\times
\int_{-c/2}^{c/2}
H_s(x)\boldsymbol u_\perp(x)\,
{\rm d}x ,    
\end{equation}
where the response kernel is
\begin{equation}
\label{eq:theory_HsKernel}
H_s(x)
=
\frac{(c/2-s)^2}{2c}
+
\frac{2x(c/2-s)^2(c+s)}{c^3}
-
(x-s)\Theta(x-s),    
\end{equation}
and \(\Theta\) denotes the Heaviside function. The kernel (whose detailed derivation is reported in Appendix~\ref{sec:appBM}) combines the free-beam load-to-moment relation with the removal of the translational and rotational components of the velocity sampled along the fiber. In particular, it satisfies
\begin{equation}
\int_{-c/2}^{c/2}H_s(x)\,{\rm d}x=0,
\qquad
\int_{-c/2}^{c/2}xH_s(x)\,{\rm d}x=0.  
\end{equation}
Consequently, constant and linear transverse velocity profiles do not generate a bending moment: they are absorbed, respectively, by fiber translation and rotation. Only the non-affine part of the velocity sampled along the fiber contributes to the internal bending moment. Note that the cross product with \(\boldsymbol p\) only applies a rotation within the plane normal to the fiber and therefore does not affect the bending-moment magnitude or its mean-square value; thus, squaring and averaging over the ensemble, we obtain:
\begin{equation}
\label{eq:theory_bendingMomentMeanSquaredDef}
\left\langle|\boldsymbol M(s)|^2\right\rangle
 = \xi_\perp^2
\left\langle
\left|
\int_{-c/2}^{c/2}
H_s(x)\boldsymbol{u}_\perp(x,t)\,{\rm d}x
\right|^2
\right\rangle .    
\end{equation}
Homogeneity and the zero integral of \(H_s\) give (full derivation in Appendix~\ref{sec:appBM}):
\begin{equation}
\label{eq:theory_bendingMomentMeanSquaredD}
\left\langle|\boldsymbol M(s)|^2\right\rangle
=
-\frac{\xi_\perp^2}{2}
\int_{-c/2}^{c/2}
\int_{-c/2}^{c/2}
H_s(x)H_s(x')
D_\perp(|x-x'|) \,
 {\rm d}x\,{\rm d}x'.
\end{equation}
The mean-square moment is therefore determined by the complete two-point statistics of the transverse slip, rather than by the local slip variance alone. Assuming random alignment allows us to plug the unbiased transverse structure function of equation~\eqref{eq:theory_Dboth} and obtain:
\begin{equation}
\label{eq:theory_bendingMomentMeanSquaredAnalitical}
\left\langle|\boldsymbol M(s^{\star})|^2\right\rangle
=
\xi_\perp^2C_2\varepsilon^{2/3}c^{14/3}
F_M(s^{\star}),
\end{equation}
where:
\begin{equation}
\label{eq:theory_bendingMomentFM}
\begin{aligned}
F_M(s^{\star})
&=
-\frac43
\int_{-1/2}^{1/2}
\int_{-1/2}^{1/2}
h_s^{\star}(y)h_s^{\star}(z)|y-z|^{2/3}
\,{\rm d}y\,{\rm d}z,
\\
h_s^{\star}(y)
&=
\frac12 \left( \frac12-s^{\star} \right)^2
+
2y\left( \frac12-s^{\star} \right)^2(1+s^{\star})
-
(y-s^{\star})\Theta(y-s^{\star}).
\end{aligned}
\end{equation}
where $h_s^\star(y) \equiv H_s(cy)/c$ and $y = x/c$ (see Appendix \ref{sec:appBM} for the full derivation). The integral in equation~\eqref{eq:theory_bendingMomentFM} can be solved in closed form, and it reads:
\begin{equation}
\label{eq:theory_bendingMomentFMprofile}
\begin{aligned}
F_M(s^\star) = & 
\frac{3}{1540}
\left(\frac14-(s^\star)^2\right)^2
\Bigg[
19+44(s^\star)^2
-12\left(4-3s^\star\right)
\left(\frac12+s^\star\right)^{8/3}
\\
& -12\left(4+3s^\star\right)
\left(\frac12-s^\star\right)^{8/3}
\Bigg],
\end{aligned}
\end{equation}
that is a symmetric profile that vanishes at both free endpoints and peaks at the fiber center. By further averaging this profile over the fiber length and scaling the equation with Kolmogorov units, we obtain the normalized mean-squared bending moment, which reads:
\begin{equation}
\label{eq:theory_bendingMomentScaling}
\frac{\left\langle \overline{M^2} \right\rangle}{C_2 \, \nu^{7/2} \xi_{\perp}^2 \varepsilon^{-1/2}}
= C_M \left( \frac{c}{\eta} \right)^{14/3}, 
\end{equation}
where $C_M = 576/2977975 \approx 1.9 \times 10^{-4}$ is a constant that is calculated analytically from the integral of equation~\eqref{eq:theory_bendingMomentFMprofile}.

%% file: sections/numerical_methods.tex
\section{Numerical methods}

We tested the theoretical predictions by numerically integrating SBT fibers in homogeneous isotropic turbulence. The carrier flow was obtained from a forced isotropic turbulence simulation available through the Johns Hopkins Turbulence Database, resolved on a periodic grid of $1024^3$ points at a Taylor Reynolds number of $433$ \citep{li2008public,perlman2007data}. We considered 14 fiber lengths spanning the range $10\eta \leq c \leq 400\eta$, with 200 independent trajectories integrated for each length. The fibers were initialized at the first available time step in the dataset, when the turbulent flow is already statistically stationary, at uniformly distributed random positions and with random orientations. Each trajectory was then integrated for a total duration of four integral time scales; the first integral time scale is discarded to make sure that all the fibers reached their natural alignment state, regardless of their length \citep{pujara2019scale}. The SBT equations were solved by uniformly discretizing the fiber centerline with a spatial resolution $\Delta s=\eta$, a finer discretization than that of \citet{pujara2019scale}. At each time step, the fluid velocity at the centerline points was obtained using \textit{lag8} spatial interpolation and \textit{pchip} temporal interpolation. The fiber center-of-mass position and orientation were advanced using a first-order forward-Euler scheme with a time step $\Delta t=0.0448\,\tau_\eta$, the same time step as in \citep{pujara2019scale}. Finally, the local fiber velocity was reconstructed from the translational and rotational motion of the rigid fiber, and the local slip velocity was evaluated at each centerline point as the difference between the fiber and fluid velocities at the same location.

\begin{figure*}
\centering
\includegraphics[width=.46\textwidth]{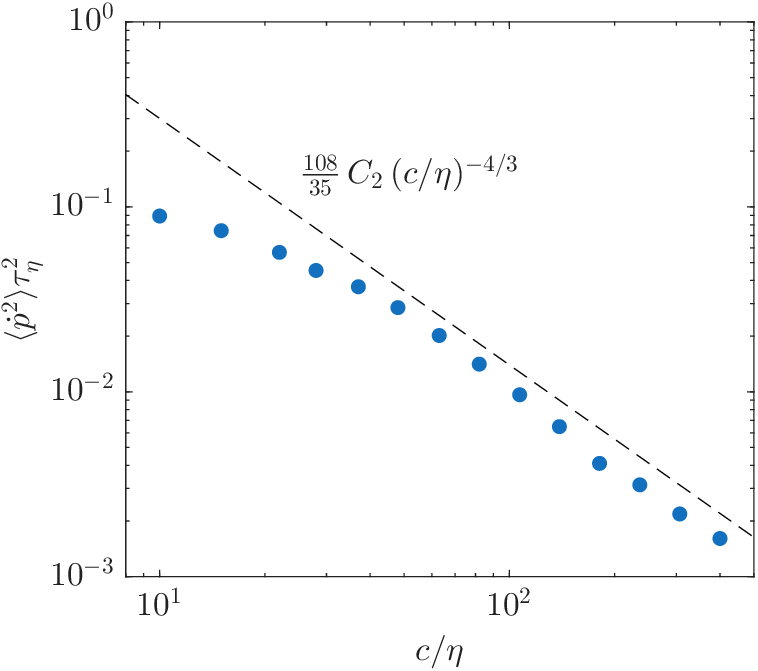}\hfill
\includegraphics[width=.46\textwidth]{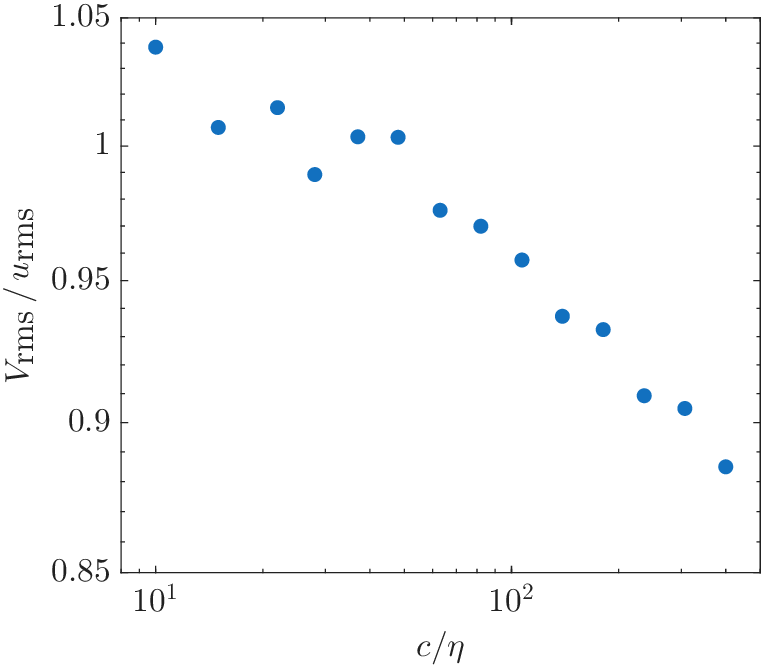}
\caption{Rotational and translational statistics of inertialess slender fibers as functions of the fiber length $c$. (a) Variance of the tumbling rate; the dashed line is the theoretical prediction given by SBT with random alignment. (b) Root mean square of the fiber center-of-mass velocity.}
\label{fig:validation}
\end{figure*}

To validate the numerical implementation, we first examine the fibers' rotational and translational statistics. Figure~\ref{fig:validation} (a) shows the variance of the tumbling rate, $\langle \dot{p}^{2}\rangle$, as a function of the fiber length $c$. For fibers within the inertial range, the tumbling rate is set by transverse velocity differences across the fiber, such that $|\dot{\boldsymbol{p}}|\sim \delta u_{\perp}(c)/c$ \citep{brizzolara2021fiber}. Using Kolmogorov scaling, $\delta u(c)\sim(\varepsilon c)^{1/3}$, this leads to $\langle |\dot{\boldsymbol{p}}|^{2}\rangle\sim\varepsilon^{2/3}c^{-4/3}$. The present data recover both the predicted exponent and the reported prefactor, which is slightly lower than $108/35$ value predicted by SBT and random alignment \citep{parsa2014inertial}, in agreement with previous experimental and numerical studies of inertialess rods in homogeneous isotropic turbulence \citep{parsa2014inertial,pujara2019scale}. Note that here, and throughout the whole results section, the Kolmogorov constant is fixed at the typical value of $2.1$ \citep[][chapter 6, section 6.2]{pope2000turbulent}. Concerning translation, we consider the root-mean-square of the center-of-mass velocity, $V_{\textrm{rms}} = \sqrt{\sum_{i=1}^3 \langle V_i^2 \rangle/3}$. Because the translational velocity $V_{\textrm{rms}}$ is the fluid velocity averaged along the fiber, it decreases with $c$ as an increasing fraction of the small-scale fluctuations is filtered out. Unlike the tumbling-rate variance, $V_{\textrm{rms}}$ retains a contribution from the large-scale velocity field and is therefore not expected to exhibit a pure inertial-range power scaling, as in pair correlation functions. This has generally been observed for coarse-graining symmetric filters \citep{hamba2022scale}. Figure~\ref{fig:validation} (b) shows that $V_{\textrm{rms}}$ computed from our data decreases as $c$ increases in a non-power-law way, consistent with the theoretical predictions \citep{olson1998motion} and data reported in the literature \citep{shin2005rotational}.

%% file: sections/results_and_discussion.tex
\section{Results and discussion}

\begin{figure}
\centering
\includegraphics[width=.46\textwidth]{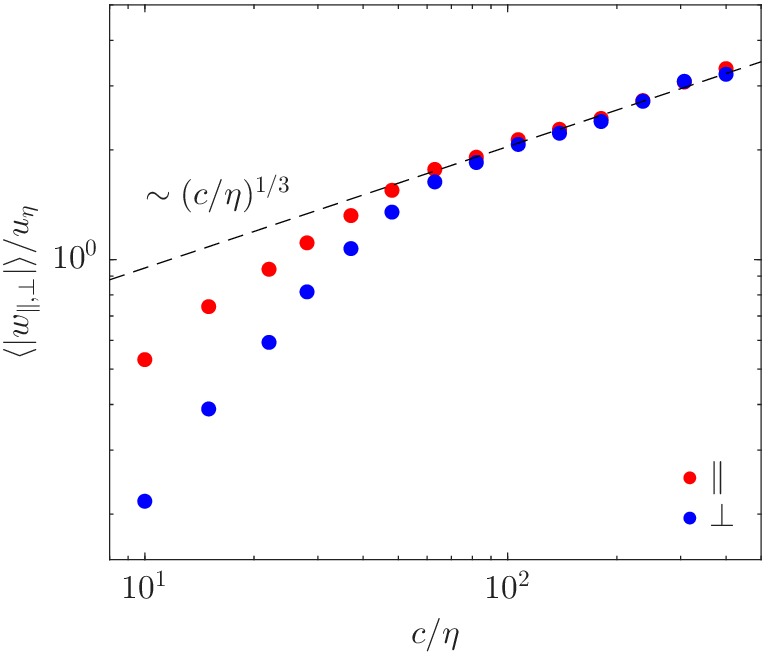}\qquad
\caption{Mean absolute longitudinal and transverse slip velocities as a function of fiber length $c$. The dashed line represents the mean-field Kolmogorov prediction. The blue and red markers represent the transverse and longitudinal components, respectively.}
\label{fig:slip}
\end{figure}

Figure~\ref{fig:slip} shows the mean absolute longitudinal and transverse slip velocities as functions of the fiber length. Both components increase with $c$, reflecting the progressively larger velocity variations sampled along the body. For $c\gtrsim60\eta$, the longitudinal and transverse slip approach the Kolmogorov scaling. At sufficiently large lengths, the local mismatch between the rigid-body motion of the fiber and the surrounding fluid is therefore controlled by inertial-range velocity differences at scales proportional to the fiber length. At smaller lengths, both components display a substantially steeper, approximately linear dependence on $c$, marking a broad crossover from the smooth dissipation-range velocity field to inertial-range behavior. A similarly broad dissipation-to-inertial-range crossover has been reported for long-rod tumbling statistics \citep{parsa2014inertial,pujara2019scale}, consistent with figure \ref{fig:validation} (a); however, this crossover differs from that of the tumbling rate because the two quantities weight the velocity field along the fiber differently. In particular, the tumbling rate is constructed from transverse velocity increments over separations $2s$, and the additional factor $s$ preferentially weights the largest separations near the fiber endpoints \citep{brizzolara2021fiber}. The slip velocity, by contrast, is the local residual after subtracting the rigid-body translation and rotation and therefore contains contributions from velocity differences over the full range, without the same direct bias toward the endpoint increment. The greater contribution of sub-$c$ separations makes the slip more sensitive to dissipative-scale contamination, which explains why its inertial-range scaling emerges only for comparatively long fibers. The longitudinal component exhibits a slightly shallower increase in the crossover regime and reaches the $c^{1/3}$ behavior somewhat earlier than the transverse component. This difference is consistent with their distinct kinematic projections: translation removes only the spatial mean from the longitudinal velocity, whereas rotation additionally removes the best linear transverse variation along the fiber.

\begin{figure*}
\centering
\includegraphics[width=.46\textwidth]{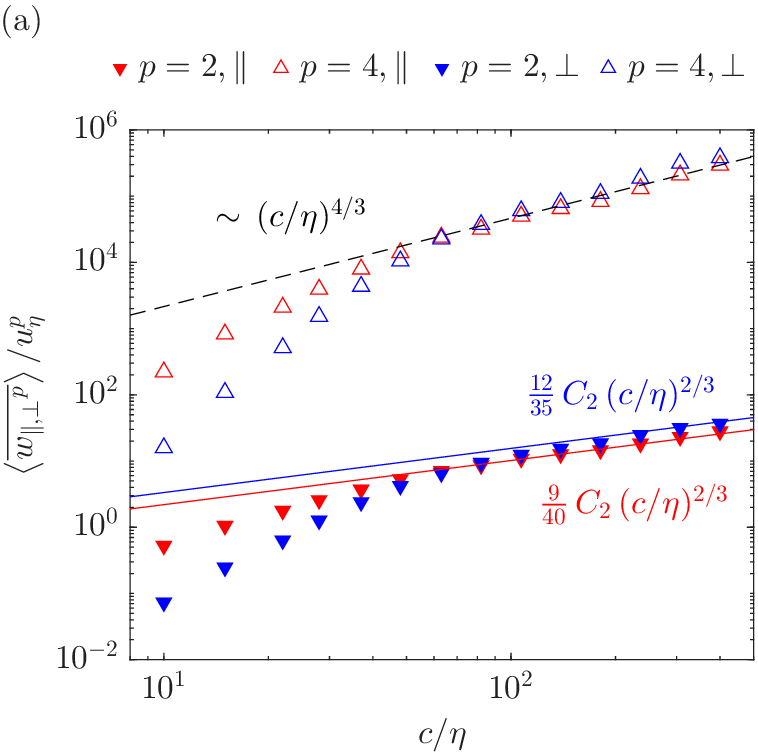}\hfill
\includegraphics[width=.46\textwidth]{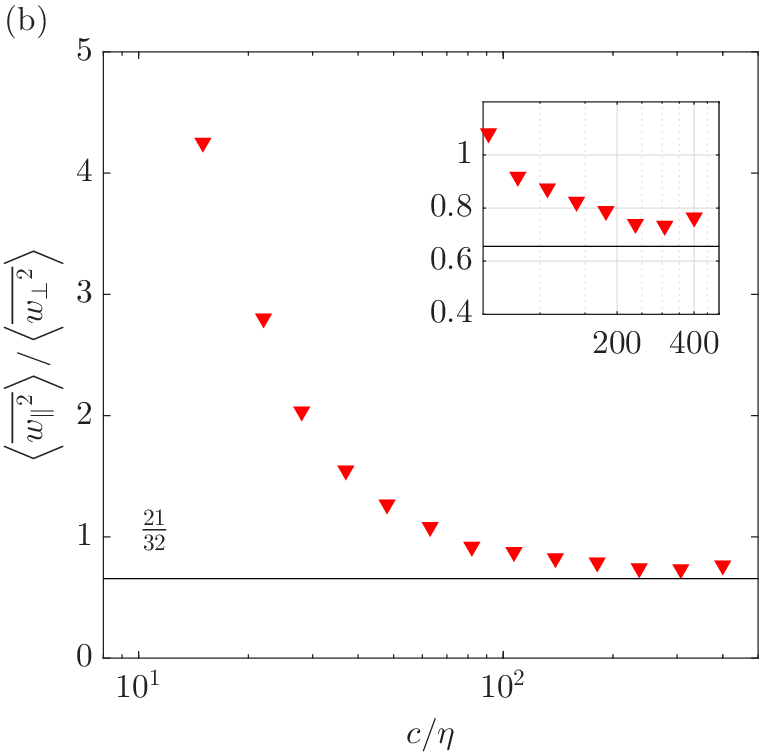}
\caption{Slip-velocity moments as functions of the fiber length. (a) Second- and fourth-order moments of the longitudinal and transverse slip velocities; the fourth-order data are multiplied by a factor of $100$ for visualization purposes. The solid and dashed lines indicate the reference scalings for the second- and fourth-order moments, respectively. (b) Ratio of the longitudinal and transverse second-order moments; the horizontal line indicates the theoretical value of $21/32$; the inset zooms in on the large-$c$ portion of the data to highlight the mismatch.}
\label{fig:moments}
\end{figure*}

Figure~\ref{fig:moments}(a) shows the second- and fourth-order moments of the longitudinal and transverse slip velocities as functions of fiber length. At sufficiently large $c/\eta$, the second- and fourth-order moments approach the scaling $c^{p/3}$, consistent with a mean-field approximation (equation~\eqref{eq:theory_slipMomentsK41mf}). The solid lines, corresponding to the second-order moment theoretical predictions (equations~\eqref{eq:theory_slipVariancesK41}) of both the longitudinal (prefactor $9/40 \simeq 0.23$) and transverse (prefactor $12/35 \simeq 0.34$) components, appear in reasonable agreement with the data. To further test the theory, we compute the ratio between the longitudinal and transverse components, $\left\langle\overline{w_{\parallel}^{2}} \right\rangle / \left\langle\overline{w_{\perp}^{2}} \right\rangle$, which is predicted to converge to the constant value $21/32$ in the inertial range. This quantity, shown in figure~\ref{fig:moments}(b), approaches a nearly constant value, smaller than $1$, for $c>100\,\eta$, although a small systematic difference from the theoretical prefactor remains; see the inset of figure~\ref{fig:moments}(b). The likely origin of these discrepancies is the preferential alignment that SBT fibers are known to manifest between their orientation and the turbulent velocity field \citep{pujara2019scale}, which also causes the discrepancy with the prefactor $108/35$ of the tumbling rate shown in figure~\ref{fig:validation}(a). Indeed, the analytical prediction is obtained from unconditional longitudinal and transverse structure functions and therefore implicitly neglects correlations between $\boldsymbol{p}$ and the surrounding flow topology. We support this hypothesis by showing that randomizing the flow sampling direction (the fiber orientation) while moving along the same SBT fiber trajectories makes the discrepancy between the theoretical prediction and the data disappear (figure~\ref{fig:momentsRandom} in appendix~\ref{sec:appAlignmentsEffect}).

\begin{figure*}
\centering
\includegraphics[height=.35\textwidth]{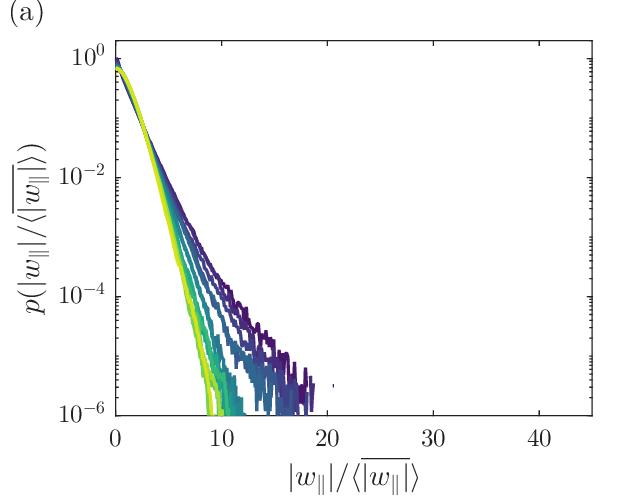}\hfill
\includegraphics[height=.35\textwidth]{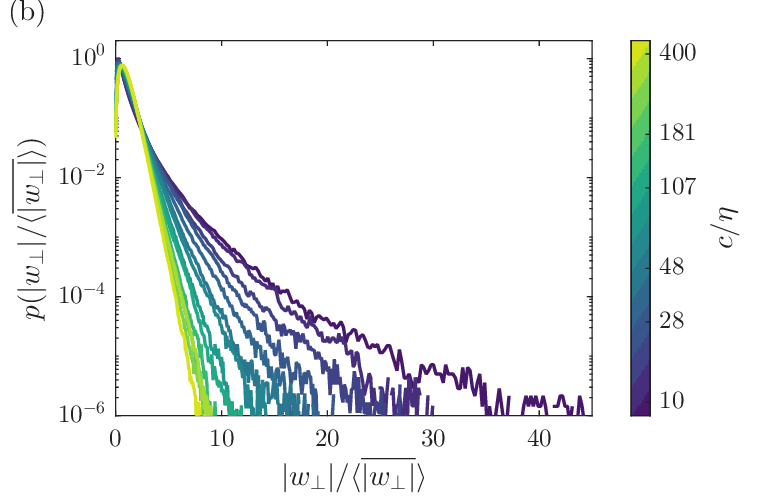}
\caption{Probability density functions of the longitudinal (a) and transverse (b) slip velocity magnitudes for increasing fiber lengths ($c/\eta$ from $10$ to $400$). The distributions are normalized by their respective mean absolute values.}
\label{fig:pdfs}
\end{figure*}

Figure~\ref{fig:pdfs} shows the probability density functions of the absolute longitudinal and transverse slip velocities, normalized by their respective characteristic amplitudes. For the longest fibers, both distributions exhibit approximately exponential tails. As $c$ decreases, the tails broaden progressively, indicating that slip becomes increasingly intermittent as fiber length approaches the dissipative scales. This behavior reflects the scale dependence of turbulent velocity differences: long fibers combine fluctuations over a broad range of positions along their centerline, thereby reducing the relative influence of localized extreme events, whereas shorter fibers are more directly affected by intense small-scale velocity gradients. The persistence of exponential rather than Gaussian tails at large $c$ indicates that this spatial averaging does not completely suppress the non-Gaussianity of the underlying turbulent velocity increments, because the contributions sampled along the fiber remain spatially correlated. The transverse slip displays systematically broader tails than the longitudinal component, consistent with the stronger intermittency generally observed for transverse velocity increments and gradients in isotropic turbulence \citep{dhruva1997transverse}. Physically, intense transverse fluctuations are closely associated with localized vortical motions, whereas longitudinal fluctuations are more directly related to strain and compression along the separation direction. In the present problem, the difference may be further enhanced by the rigid-body projection: rotation removes the mean linear transverse variation along the fiber, so that large values of $|\boldsymbol{w}_{\perp}|$ identify strongly nonlinear and spatially localized transverse velocity variations that cannot be represented by a rigid rotation. These events therefore produce particularly intermittent transverse-slip statistics.

\begin{figure*}
\centering
\includegraphics[height=.35\textwidth]{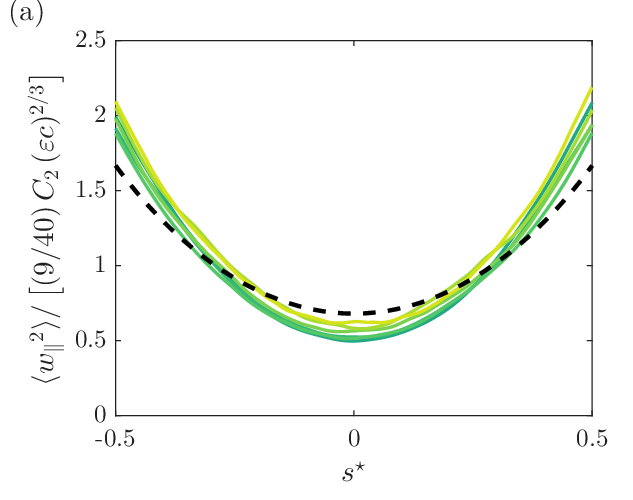}\hfill
\includegraphics[height=.35\textwidth]{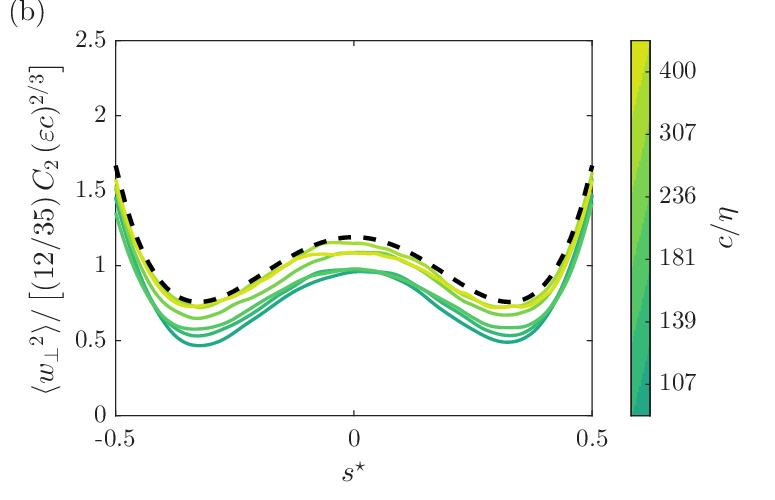}
\caption{Mean-square longitudinal and transverse slip-velocity profiles along the fiber centerline. The slip velocities are squared and averaged over the ensemble and time while retaining their dependence on the normalized curvilinear coordinate $s^{\star} = s/c$. The normalization is carried out with the theoretically predicted moments from equation~\eqref{eq:theory_slipVariancesK41}. Panels (a) and (b) show the longitudinal and transverse components, respectively, for different fiber lengths $c/\eta \geq100$; the dashed line represents the theoretical prediction of equations~\eqref{eq:theory_longitudinalSlipProfile} and \eqref{eq:theory_transverseSlipProfile}.}
\label{fig:profiles}
\end{figure*}

Figure~\ref{fig:profiles} shows the variance of the longitudinal and transverse slip velocities as functions of the normalized curvilinear coordinate $s^{\star} = s/c$. The longitudinal slip variance displays a minimum at the fiber center and increases monotonically toward the endpoints. This behavior follows directly from $w_{\parallel}(s)=\overline{u_{\parallel}}-u_{\parallel}(s)$. At the center, the local velocity is compared with an average constructed symmetrically from points on both sides, whereas near an endpoint the average contains velocity differences sampled only toward the interior of the fiber and over separations extending up to $c$. Consequently, the variance of the longitudinal residual is smallest at $s=0$ and largest at $s=\pm c/2$. The transverse profile is more structured because the fiber rotation additionally removes the best linear approximation to the transverse velocity. At the center, the rotational contribution $s\dot{\boldsymbol{p}}$ vanishes, leaving a finite difference between the local transverse velocity and its spatial average and producing a central maximum. Moving away from the center, the rotational term increasingly compensates for the local transverse variation, leading to two symmetric minima. Closer to the endpoints, however, the sampled turbulent velocity deviates from the globally fitted linear profile, and the transverse slip increases again, reaching a maximum at the fiber ends. The two off-center minima are therefore a geometrical consequence of subtracting both the mean and the first spatial moment of the transverse velocity, rather than evidence of an additional characteristic turbulent scale. Indeed, assuming an inertial-range structure function $D_{\perp}(r)\sim r^{2/3}$, the point-wise variance predicted by the rigid-body projection exhibits symmetric minima at approximately $|s|/c\simeq0.32$, together with a local maximum at the center and larger maxima at the endpoints. In any case, both the longitudinal and transverse slip velocity variance profiles are in reasonable agreement with the theoretical prediction of equations~\eqref{eq:theory_longitudinalSlipProfile} and \eqref{eq:theory_transverseSlipProfile} without any fitting parameters, although these have been derived assuming Kolmogorov scaling for all $r \in [0, c]$ regardless of how large $s$ is compared to $\eta$. 

\begin{figure*}
\centering
\includegraphics[height=.35\textwidth]{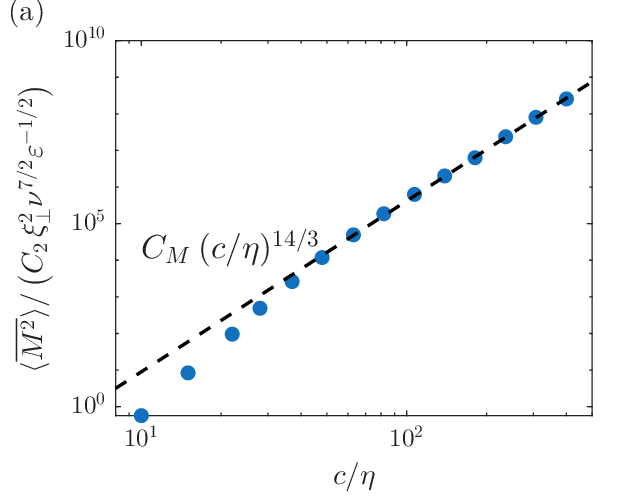}\hfill
\includegraphics[height=.35\textwidth]{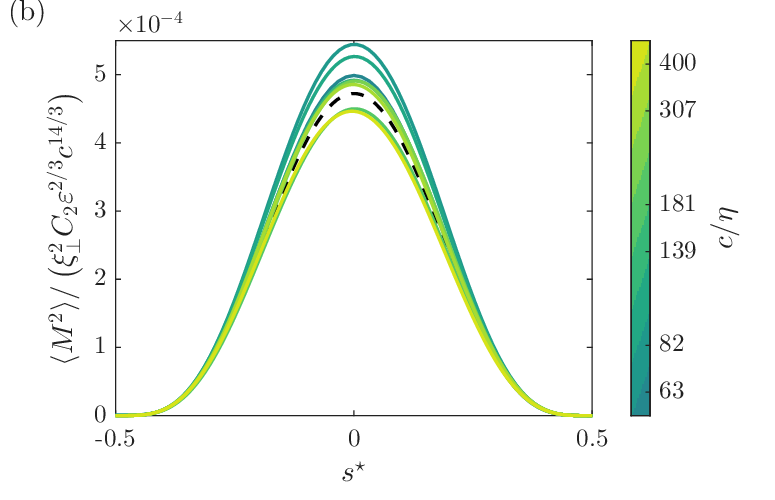}\\
\caption{(a) Mean-squared bending moment, averaged over both the fiber length and the ensemble; the dashed line represents the theoretical prediction of equation~\eqref{eq:theory_bendingMomentScaling}. (b) Mean-squared bending moment profiles, obtained by squaring and averaging over the ensemble and time while retaining their dependence on the normalized curvilinear coordinate $s^{\star} = s/c$., compared to the theoretical prediction of equation~\eqref{eq:theory_bendingMomentFMprofile} for fibers with $c/\eta \geq 60$, where the scaling follows the theoretical prediction, according to panel (a).}
\label{fig:bm}
\end{figure*}

Finally, figure~\ref {fig:bm} compares the bending-moment statistics from the numerical SBT data with the theoretical predictions. Here, it is worth noting that the transverse drag coefficient $\xi_{\perp}$ appears in the definition of $\mathbf{M}$ as a multiplicative constant, without playing any role in defining the fiber kinematics; then, $\xi_{\perp}$ is factored out in the ordinates of figure~\ref{fig:bm}, so that its exact value does not matter for the analysis reported here. Figure~\ref{fig:bm} (a) shows that the fiber-averaged mean-squared bending moment approaches the predicted $c^{14/3}$ dependence as the fiber length enters the inertial range. In addition to capturing the correct scaling, the analytically predicted coefficient $C_M$ agrees remarkably well with the data, showing that this observable is approximately insensitive to SBT characteristic alignments (dashed line in the figure). Figure~\ref{fig:bm} (b) shows that the normalized profiles obtained for different fiber lengths in the inertial range ($c>60\eta$) approximately collapse onto the same master curve.

%% file: sections/conclusions.tex
\section{Conclusions}

In this work, we introduced the instantaneous local slip velocity of a rigid, inertialess slender fiber in homogeneous isotropic turbulence. Although the total hydrodynamic force and torque vanish, the fiber does not follow the fluid locally because its rigid-body motion can reproduce only a translation and a rotation, whereas the turbulent velocity varies nonlinearly along its centerline. The resulting slip is therefore an intrinsic finite-length effect, present even in the absence of particle inertia. By decomposing the slip into longitudinal and transverse components, we showed that its statistics can be related directly to turbulent velocity structure functions. For fibers sufficiently long to sample a significant part of the inertial range, both components approach Kolmogorov scaling $\langle |w|\rangle\sim(\varepsilon c)^{1/3}$, while shorter fibers exhibit a broad crossover controlled by the smooth and intermediate-scale structure of the velocity field.

The predicted slip provides a practical criterion for assessing the validity of slender-body simulations. Classical slender-body theory assumes that the flow around each fiber cross-section is locally dominated by viscous stresses, so that the hydrodynamic force per unit length is linear in the local fiber-fluid relative velocity. For a fiber of diameter $d$, this condition requires the local diameter-based Reynolds number (equation~\eqref{eq:intro_localRe}) to remain small. Combining this definition with the inertial-range slip scaling \eqref{eq:theory_slipMomentsK41mf} gives the estimate $Re_d\sim d(\varepsilon c)^{1/3}/\nu$, or equivalently $Re_d\sim(d/\eta)(c/\eta)^{1/3}$ in Kolmogorov units, apart from a component-dependent prefactor. Thus, even an inertialess fiber with a high aspect ratio may exit the locally viscous regime as its length increases, because the turbulent velocity difference that the rigid body must accommodate grows with $c$. The conventional slenderness requirement $d/c\ll1$ is therefore not sufficient by itself: the additional condition $(d/\eta)(c/\eta)^{1/3}\ll1$ must also be considered when the fiber lies in the inertial range.

Because the slip velocity is intermittent, the applicability of slender-body theory cannot be assessed solely from its mean or root-mean-square value. Exponential and broader-than-exponential tails imply that instantaneous portions of a fiber may intermittently exceed a $Re_d$ of order unity even when the average value remains small. When simulating a fiber of finite diameter with the SBT, a more informative validation should therefore examine the distribution of $Re_d(s,t)$, for example, via its upper percentiles or the fraction of the fiber and time for which $Re_d>1$. The present results provide the length dependence needed to estimate these quantities and to identify combinations of $c$, $d$, $\varepsilon$, and $\nu$ for which the assumption of linear local drag remains, on average, self-consistent. Conversely, when this condition is violated, corrections associated with finite cross-sectional Reynolds number and nonlinear drag should be expected, even if the fiber translational and rotational inertia remain negligible. The slip framework developed here therefore offers a direct bridge between the statistics of inertial-range turbulence and the applicability range of slender-body descriptions of real fibers.

We now consider the implications of finite-size-induced slip for real-world fibers. Real fibers used in experiments always have finite inertia, making it difficult to distinguish inertia-induced relative motion from slip arising purely from their finite size. At the same time, the local slip considered throughout this work is generally inaccessible experimentally because resolving the fluid velocity at each point along the fiber centerline is both practically impossible (due to finite resolution) and conceptually ill-posed (because of the no-slip condition that holds between the fiber surface and the flow, which makes the slip velocity exactly equal to zero at the fiber surface). Quantifying the local slip velocity as defined in this work requires some degree of coarse-graining around the fiber axis, which is extremely difficult to access because of the limited resolution of three-dimensional flow measurements. An experimentally accessible alternative is the coarse-grained slip, defined as the difference between the fiber center-of-mass velocity and the fluid velocity averaged over a sphere of diameter equal to the fiber length (see equation~\eqref{eq:cgSlipDef}). As shown in Appendix \ref{sec:appCgSlip}, even for an inertia-free SBT fiber, this quantity has a finite variance and, in the inertial range, follows Kolmogorov scaling as $\left\langle|\boldsymbol{W}|^2\right\rangle = \left[(11/3)c_{LS} - (111/56)\right] C_{2} \left( \varepsilon c \right)^{2/3}$, where $c_{LS}$ is a constant arising from the coarse graining volume geometry (full derivation in Appendix \ref{sec:appCgSlip}). By combining three-dimensional fiber tracking with particle-tracking velocimetry measurements of the surrounding flow \citep[as, e.g., in ][]{gambino2026alignments,brizzolara2021fiber,ni2015measurements,coliban2026experimental}, one can measure the same quantity directly for real fibers and compare it with this inertialess prediction. A nonzero coarse-grained slip should therefore not be interpreted on its own as evidence of particle inertia, since part of it reflects an intrinsic finite-length filtering effect. Rather, the inertialess SBT result provides a baseline against which systematic departures in magnitude, scaling, or statistics can identify additional contributions from particle inertia. In this sense, coarse-grained slip offers a practical route to disentangle kinematic finite-size effects from genuinely inertial mechanisms in experiments with finite-mass fibers.

Finally, this analysis of slip velocity provides a rigid-fiber counterpart to curvature scalings previously reported for flexible fibers and inferred from dimensional or approximate arguments. \citet{olivieri2022fully} observed that the mean of instantaneous maximum curvatures follows a $c^{7/3}$ dependence in the weak-deformation regime, although they reported the scaling in terms of non-dimensional bending rigidity instead of length. Through the Euler–Bernoulli relation between curvature and bending moment in the quasi-static framework, their result implicitly corresponds to the same bending-moment scaling found here, although their observable was the maximum curvature of a dynamically deforming fiber rather than the bending-moment statistics of a rigid fiber. \citet{mazzino2026turbulence} subsequently derived this scaling in terms of curvature within a quasi-static fragmentation theory by expanding the turbulent forcing about the fiber midpoint and extending its leading spanwise-odd, linear contribution over the entire fiber. The present approach removes this assumption on the load shape: by retaining the complete transverse SBT residual and its two-point covariance, it predicts not only a characteristic or maximum bending moment scaling, but its complete mean-square spatial profile and numerical prefactor in the limit of a rigid SBT fiber. Earlier experimental investigations by \citet{gay2018characterisation} and \citet{brouzet2021laboratory} provide additional support for the predicted spatial structure, since moderately deformable fibers were found to exhibit curvature profiles that vanish at the free ends and attain their largest values near the fiber center. These studies do not, however, provide independent confirmation of the \(c^{7/3}\) law: \citet{gay2018characterisation} obtained a different spatial scaling in the highly flexible nonlinear limit, whereas \citet{brouzet2021laboratory} claim a $c^3$ dependence for the maximum of the time-averaged curvature profile of short fibers. This latter scaling is compatible with our data for short fibers ($c<60\eta$), where the scaling is steeper. Moreover, even the data of \citet{brouzet2021laboratory} show a $c^{7/3}$ scaling, although in a narrow range of lengths. The simultaneous agreement found here in length scaling, magnitude, and the complete spatial profile therefore provides a more restrictive validation of the quasi-static prediction and shows that rigid-fiber slip already contains quantitative information about the internal mechanical loading that would act on a fiber with large but finite stiffness.

%% file: sections/appendices.tex
\appendix

\section{\label{sec:appLocalSlip} Full derivation of the longitudinal and transverse slip variances}

\subsection{Local slip variance, equations~\eqref{eq:theory_longitudinalSlipD} and \eqref{eq:theory_transverseSlipD}}

The longitudinal slip variance (first equation in \eqref{eq:theory_slipVariances}) can be expressed in terms of the longitudinal structure function as follows:
\begin{equation}
\begin{aligned}
\left\langle \overline{w_{\parallel}^{2}} \right\rangle
&= \left\langle
\frac{1}{c}
\int_{-c/2}^{c/2}
w_{\parallel}^{2}(s)\,ds
\right\rangle
\\
&= \left\langle
\frac{1}{c}
\int_{-c/2}^{c/2}
\left(
\overline{u}_{\parallel}
-
u_{\parallel}(s)
\right)^{2}
\,ds
\right\rangle
\\
&= \left\langle
\frac{1}{2c^{2}}
\int_{-c/2}^{c/2}
\int_{-c/2}^{c/2}
\left[
u_{\parallel}(s)
-
u_{\parallel}(s')
\right]^{2}
\,ds\,ds'
\right\rangle
\\&
= \frac{1}{2c^{2}}
\int_{-c/2}^{c/2}
\int_{-c/2}^{c/2}
D_{\parallel}(|s-s'|)
\,ds\,ds'
\\&
=\frac{1}{c^{2}}\int_{0}^{c}(c-r)D_{\parallel}(r) \, dr.
\end{aligned}    
\end{equation}
The third equality follows from the pairwise representation
of the variance, a special case of Korkine's identity; see, e.g., \citep{elezovic2007some}. 

The transverse slip variance (second equation in \eqref{eq:theory_slipVariances}) can be expressed in terms of the transverse structure function as follows:
\begin{equation}
\begin{aligned}
\left\langle \overline{w_{\perp}^{2}} \right\rangle
&=
\left\langle
\frac{1}{c}
\int_{-c/2}^{c/2}
w_{\perp}^{2}
\,ds
\right\rangle
\\
&=
\left\langle
\frac{1}{c}
\int_{-c/2}^{c/2}
\left[
\left(
\overline{u}_{\perp}
-
u_{\perp}(s)
\right)
+
\frac{12}{c^{2}}\,s\,\overline{u_{\perp}s}
\right]^{2}
\,ds
\right\rangle
\\
&=
\underbrace{
\left\langle
\frac{1}{c}
\int_{-c/2}^{c/2}
\left(
\overline{u}_{\perp}
-
u_{\perp}(s)
\right)^{2}
\,ds
\right\rangle
}_{\ast}
\\
&\quad+
\underbrace{
\left\langle
\frac{1}{c}
\int_{-c/2}^{c/2}
\left(
\frac{12}{c^{2}}\,s\,\overline{u_{\perp}s}
\right)^{2}
\,ds
\right\rangle
}_{\ast \ast}
\\
&\quad+
\underbrace{
\left\langle
\frac{1}{c}
\int_{-c/2}^{c/2}
2\,\frac{12}{c^{2}}\,s\,
\left(
\overline{u}_{\perp}
-
u_{\perp}(s)
\right)
\overline{u_{\perp}s}
\,ds
\right\rangle
}_{\ast \ast \ast}.
\end{aligned}   
\end{equation}
The first term possesses an identical form to the longitudinal component:
\begin{equation}
\ast = \frac{1}{c^{2}}\int_{0}^{c}(c-r)D_{\perp}(r) \, dr.
\end{equation}
The second and third terms can be directly computed, yielding: 
\begin{equation}
\begin{aligned}
\ast \ast
&=
\frac{1}{c}\frac{144}{c^{4}}
\left\langle
\left(\overline{u_{\perp}s}\right)^{2}
\right\rangle
\int_{-c/2}^{c/2}s^{2}\,ds
=
\frac{12}{c^{2}}
\left\langle
\left(\overline{u_{\perp}s}\right)^{2}
\right\rangle,
\end{aligned}
\end{equation}
\begin{equation}
\begin{aligned}
\ast \ast \ast
&=
\left\langle
\frac{24}{c^{3}}
\int_{-c/2}^{c/2}
s\,
\left(
\overline{\mathbf{u}}_{\perp}
-
\mathbf{u}_{\perp}(s)
\right)
\cdot
\overline{\mathbf{u}_{\perp}s}
\,ds
\right\rangle
\\
&=
\frac{24}{c^{3}}
\left\langle
\overline{\mathbf{u}}_{\perp}
\cdot
\overline{\mathbf{u}_{\perp}s}
\int_{-c/2}^{c/2}s\,ds
-
\overline{\mathbf{u}_{\perp}s}
\cdot
\int_{-c/2}^{c/2}
s\,\mathbf{u}_{\perp}(s)\,ds
\right\rangle
\\
&=
-\frac{24}{c^{3}}
\left\langle
\overline{\mathbf{u}_{\perp}s}
\cdot
\int_{-c/2}^{c/2}
s\,\mathbf{u}_{\perp}(s)\,ds
\right\rangle
\\
&=
-\frac{24}{c^{2}}
\left\langle
\left(\overline{u_{\perp}s}\right)^{2}
\right\rangle.
\end{aligned}   
\end{equation}
where:
\begin{equation}
\left\langle
\left(\overline{u_{\perp}s}\right)^{2}
\right\rangle = -\frac{1}{12 \, c^{2}} \int_{0}^{c}(c-r) \left(c^{2}-2cr-2r^{2} \right) D_{\perp}(r) \, dr.
\end{equation}
Summing the three terms yields equation~\eqref {eq:theory_transverseSlipD}.

\subsection{\label{sec:appLocalSlipVariation} Profiles of the slip variances, equation~\eqref{eq:theory_longitudinalSlipProfile} and \eqref{eq:theory_transverseSlipProfile}}

For the longitudinal component, we have:
\begin{equation}
\left\langle w_{\parallel}^{2}(s) \right\rangle
=
\left\langle
\left(
\overline{u}_{\parallel}
-
u_{\parallel}(s)
\right)^2
\right\rangle
=
\underbrace{
\left\langle \overline{u}_{\parallel}^{\,2} \right\rangle
}_{\ast}
+
\underbrace{
\left\langle u_{\parallel}^{2}(s) \right\rangle
}_{\ast \ast}
-
\underbrace{
2\left\langle
\overline{u}_{\parallel}u_{\parallel}(s)
\right\rangle
}_{\ast \ast \ast}.
\end{equation}
We define the longitudinal velocity correlation function, assume HIT, and write it in terms of the second-order longitudinal structure function:
\begin{equation}
C_{\parallel}(r)
=
\left\langle
u_{\parallel}(s_0)
u_{\parallel}(s_0+r)
\right\rangle =
C_{\parallel}(0)
-
\frac{1}{2}D_{\parallel}(r).
\end{equation}
The three terms can be expressed explicitly as follows:
\begin{equation}
\begin{aligned}
\ast
&=
\left\langle
\left[
\frac{1}{c}
\int_{-c/2}^{c/2}
u_{\parallel}(s)\,ds
\right]
\left[
\frac{1}{c}
\int_{-c/2}^{c/2}
u_{\parallel}(s')\,ds'
\right]
\right\rangle
\\
&=
\frac{1}{c^2}
\int_{-c/2}^{c/2}
\int_{-c/2}^{c/2}
\left\langle
u_{\parallel}(s)u_{\parallel}(s')
\right\rangle
\,ds\,ds'
\\
&=
\frac{1}{c^2}
\int_{-c/2}^{c/2}
\int_{-c/2}^{c/2}
C_{\parallel}\!\left(|s-s'|\right)
\,ds\,ds'.
\end{aligned}
\end{equation}

\begin{equation}
\ast \ast\
=
\left\langle
u_{\parallel}(s)u_{\parallel}(s)
\right\rangle
=
C_{\parallel}(0).
\end{equation}

\begin{equation}
\begin{aligned}
\ast \ast \ast
&=
2
\left\langle
\left[
\frac{1}{c}
\int_{-c/2}^{c/2}
u_{\parallel}(s')\,ds'
\right]
u_{\parallel}(s)
\right\rangle
\\
&=
\frac{2}{c}
\int_{-c/2}^{c/2}
\left\langle
u_{\parallel}(s)u_{\parallel}(s')
\right\rangle
\,ds'
\\
&=
\frac{2}{c}
\int_{-c/2}^{c/2}
C_{\parallel}\!\left(|s-s'|\right)
\,ds'.
\end{aligned}
\end{equation}
Combining \(\ast\), \(\ast \ast\), and \(\ast \ast \ast\), we obtain:
\begin{equation}
\left\langle w_{\parallel}^{2}(s) \right\rangle
=
\frac{1}{c^2}
\int_{-c/2}^{c/2}
\int_{-c/2}^{c/2}
C_{\parallel}\!\left(|s'-s''|\right)
\,ds'\,ds''
-
\frac{2}{c}
\int_{-c/2}^{c/2}
C_{\parallel}\!\left(|s-s'|\right)
\,ds'
+
C_{\parallel}(0).
\label{eq:wpar_local_corr}
\end{equation}
Substituting the longitudinal-correlation relation, we get:
\begin{equation}
\left\langle w_{\parallel}^{2}(s) \right\rangle
=
\frac{1}{c}
\int_{-c/2}^{c/2}
D_{\parallel}\!\left(|s-s'|\right)
\,ds'
-
\frac{1}{2c^2}
\int_{-c/2}^{c/2}
\int_{-c/2}^{c/2}
D_{\parallel}\!\left(|s'-s''|\right)
\,ds'\,ds''.
\end{equation}
The first integral can be split around \(s'=s\), while the double integral can be reduced using symmetry. Doing so yields equation~\eqref{eq:theory_longitudinalSlipProfileD}.

For the transverse component, we have:
\begin{equation}
\begin{aligned}
\left\langle
\left|\mathbf{w}_{\perp}(s)\right|^{2}
\right\rangle
&=
\left\langle
\left|
\left(
\overline{\mathbf{u}}_{\perp}
-
\mathbf{u}_{\perp}(s)
\right)
+
s\,\frac{12}{c^{2}}\,
\overline{\mathbf{u}_{\perp}s}
\right|^{2}
\right\rangle
\\
&=
\underbrace{
\left\langle
\left|
\overline{\mathbf{u}}_{\perp}
-
\mathbf{u}_{\perp}(s)
\right|^{2}
\right\rangle
}_{\ast}
+
\underbrace{
2
\left\langle
\left(
\overline{\mathbf{u}}_{\perp}
-
\mathbf{u}_{\perp}(s)
\right)
\cdot
\left(
s\,\frac{12}{c^{2}}\,
\overline{\mathbf{u}_{\perp}s}
\right)
\right\rangle
}_{\ast \ast}
+
\underbrace{
\left\langle
\left|
s\,\frac{12}{c^{2}}\,
\overline{\mathbf{u}_{\perp}s}
\right|^{2}
\right\rangle
}_{\ast \ast \ast}.
\end{aligned}
\end{equation}
We define the transverse velocity correlation function, assume HIT, and write it in terms of the second-order transverse structure function:
\begin{equation}
C_{\perp}(r) =
\left\langle
u_{\perp}(s_0)
u_{\perp}(s_0+r)
\right\rangle =
C_{\perp}(0) - \frac{1}{2}D_{\perp}(r).
\end{equation}
Using these relations, we get:
\begin{equation}
\begin{aligned}
\ast
&=
\frac{1}{c}
\int_{-c/2}^{c/2}
D_{\perp}\!\left(|s-s'|\right)\,ds'
-
\frac{1}{2c^{2}}
\int_{-c/2}^{c/2}
\int_{-c/2}^{c/2}
D_{\perp}\!\left(|s'-s''|\right)
\,ds'\,ds''
\\
&=
\frac{1}{c}
\int_{0}^{c/2+s}
D_{\perp}(r)\,dr
+
\frac{1}{c}
\int_{0}^{c/2-s}
D_{\perp}(r)\,dr
-
\frac{1}{c^{2}}
\int_{0}^{c}
(c-r)D_{\perp}(r)\,dr .
\end{aligned}
\end{equation}

\begin{align}
\ast \ast
&=
\frac{12s}{c^{3}}
\int_{-c/2}^{c/2}
s'\,
D_{\perp}\!\left(|s-s'|\right)
\,ds'
\\
&=
\frac{12s}{c^{3}}
\left[
\int_{0}^{c/2+s}
(s-r)D_{\perp}(r)\,dr
+
\int_{0}^{c/2-s}
(s+r)D_{\perp}(r)\,dr
\right].
\end{align}

\begin{equation}
\ast \ast \ast
=
-\frac{12s^{2}}{c^{6}}
\int_{0}^{c}
(c-r)
\left(
c^{2}-2cr-2r^{2}
\right)
D_{\perp}(r)\,dr .
\end{equation}
Summing \(\ast\), \(\ast \ast\), and \(\ast \ast \ast\), yields to equation~\eqref{eq:theory_transverseSlipProfileD}.

\section{Details on the calculation of the mean-squared bending moment profile and scaling, equation~\eqref{eq:theory_bendingMomentFM} and \eqref{eq:theory_bendingMomentScaling}}
\label{sec:appBM}

\subsection{Derivation of the kernel representation, equation~\eqref{eq:theory_bendingMomentHs} and \eqref{eq:theory_HsKernel}}

We first show how to rewrite equation~\eqref{eq:theory_bendingMomentDef} in the form of equation~\eqref{eq:theory_bendingMomentHs} and \eqref{eq:theory_HsKernel}. The transverse slip velocity defined in equation~\eqref{eq:theory_transverseSlip} can itself be written as an integral representation with a suitable Kernel, namely:
\begin{equation}
\boldsymbol w_\perp(\sigma)
=
\int_{-c/2}^{c/2}
K_\sigma(x)\boldsymbol u_\perp(x)\,{\rm d}x,
\end{equation}
where
\begin{equation}
K_\sigma(x)
=
\frac1c
-\delta(x-\sigma)
+\frac{12\sigma x}{c^3},
\end{equation}
$\delta$ being the Dirac delta function. It is easy to show that both the zero-th and first moments of this kernel vanish, namely:
\begin{equation}
\int_{-c/2}^{c/2}K_\sigma(x)\,{\rm d}x=0, \qquad \int_{-c/2}^{c/2} xK_\sigma(x)\,{\rm d}x=0.
\end{equation}
Substituting the kernel representation of the transverse slip into the bending moment equation gives:
\begin{equation}
\boldsymbol M(s) =
-\xi_\perp \boldsymbol p\times
\int_s^{c/2}(\sigma-s)
\int_{-c/2}^{c/2}
K_\sigma(x)\boldsymbol u_\perp(x)
\,{\rm d}x\,{\rm d}\sigma.    
\end{equation}
Interchanging the integrations and using the properties of $H_s$ yields equation~\eqref{eq:theory_bendingMomentHs} in which:
\begin{equation}
\begin{aligned}
H_s(x)=& \int_s^{c/2}(\sigma-s)K_\sigma(x)\,{\rm d}\sigma\\
&=\int_s^{c/2}(\sigma-s) \left[ \frac1c-\delta(x-\sigma)+\frac{12\sigma x}{c^3} \right] \,{\rm d}\sigma\\
&=\frac1c \int_s^{c/2}(\sigma-s)\,{\rm d}\sigma - \int_s^{c/2}
(\sigma-s)\delta(x-\sigma)\,{\rm d}\sigma + \frac{12x}{c^3}
\int_s^{c/2}\sigma(\sigma-s)\,{\rm d}\sigma\\
&=\frac{({c/2}-s)^2}{2c}+\frac{2x({c/2}-s)^2(c+s)}{c^3}-(x-s)\Theta(x-s).
\end{aligned}
\end{equation}
The zero-th and first moments of \(H_s\) vanish as they are weighted integrals of \(K_\sigma\).

\subsection{Calculation of the mean-squared bending moment}

Using the transverse velocity correlation function, the moment variance can be expressed as:
\begin{equation}
\left\langle|\boldsymbol M(s)|^2\right\rangle
=
\xi_\perp^2
\int_{-c/2}^{c/2}
\int_{-c/2}^{c/2}
H_s(x)H_s(x')
C_\perp(|x-x'|)
\,{\rm d}x\,{\rm d}x'.    
\end{equation}
Using the relation between the transverse velocity correlation and structure function, we observe that the term associated to the constant contribution multiplies the zero-th moment of $H_s$ and therefore vanishes:
\begin{equation}
C_\perp(0)
\left[
\int_{-c/2}^{c/2}H_s(x)\,{\rm d}x
\right]^2 = 0,
\end{equation}
which provides directly equation~\eqref{eq:theory_bendingMomentMeanSquaredD}. Assuming random alignment and plugging the transverse structure function a la Kolmogorov yields:
\begin{equation}
\left\langle|\boldsymbol M(s)|^2\right\rangle
=
-\frac43
\xi_\perp^2C_2\varepsilon^{2/3}
\int_{-c/2}^{c/2}
\int_{-c/2}^{c/2}
H_s(x)H_s(x')
|x-x'|^{2/3}
\,{\rm d}x\,{\rm d}x'.
\end{equation}
In order to obtain equation~\eqref{eq:theory_bendingMomentMeanSquaredAnalitical}, we have to make it non-dimensional with some suitable variables. We thus introduce the following non-dimensional variables:
\begin{equation}
s^{\star}=\frac{s}{c},
\qquad
y=\frac{x}{c},
\qquad
z=\frac{x'}{c},
\qquad
Q=\frac12-s^{\star}.
\end{equation}
Changing to these variables leads to equation~\eqref{eq:theory_bendingMomentMeanSquaredAnalitical} and thus to the integral expressed in \eqref{eq:theory_bendingMomentFM}. This integral is solved analytically, yielding equation~\eqref{eq:theory_bendingMomentFMprofile}.

\section{\label{sec:appCgSlip} Full derivation of the coarse-grained slip variance and testing over the DNS data}

We derive the coarse-grained version of the slip velocity discussed in the last section of the manuscript. The coarse-grained slip velocity is defined as the difference between the fiber center-of-mass velocity and the flow velocity coarse-grained over a sphere with a diameter equal to the fiber length, namely:
\begin{equation}
\label{eq:cgSlipDef}
\boldsymbol{W} = \boldsymbol{V} - \boldsymbol{U},
\end{equation}
where $\boldsymbol{U}$ is the velocity filtered on a sphere $\Omega$ centered at the fiber center of mass and whose diameter is equal to the length of the fiber, namely:
\begin{equation}
\boldsymbol{U} = 
\frac{1}{B}
\int_{|\mathbf r|<c/2}
\mathbf u(\mathbf X_0+\mathbf r)\,d^3r, \qquad B=\frac{4\pi}{3}\left(\frac c2\right)^3.
\end{equation}
We aim to compute the variance of the slip velocity, namely:
\begin{equation}
\label{eq:cgSlip}
\left\langle|\boldsymbol{W}|^2\right\rangle =
\left\langle|\boldsymbol{V}|^2\right\rangle +
\left\langle|\boldsymbol{U}|^2\right\rangle -
2\left\langle\boldsymbol{V}\cdot\boldsymbol{U}\right\rangle.
\end{equation}
We assume the fibers to be in HIT. We introduce the pair correlation function of the velocity between two points in space, defined with the dot product:
\begin{equation}
C(r) = \left\langle \mathbf u(\mathbf x)\cdot \mathbf u(\mathbf x+\mathbf r) \right\rangle.    
\end{equation}
Homogeneity and isotropy imply that it depends only on the position difference between the point pair \(r=|\mathbf r|\). We consider the absolute value second-order structure function $D(r)$. By definition, we have: 
\begin{equation}
\begin{aligned} D(r)
&=
\left\langle
|\mathbf u(\mathbf x+\mathbf r)-\mathbf u(\mathbf x)|^2
\right\rangle
\\
&=
\left\langle|\mathbf u(\mathbf x+\mathbf r)|^2\right\rangle
+
\left\langle|\mathbf u(\mathbf x)|^2\right\rangle
-
2\left\langle
\mathbf u(\mathbf x+\mathbf r)\cdot\mathbf u(\mathbf x)
\right\rangle.
\end{aligned}
\end{equation}
Homogeneity implies that $\left\langle|\mathbf u(\mathbf x+\mathbf r)|^2\right\rangle =
\left\langle|\mathbf u(\mathbf x)|^2\right\rangle = C(0)$, thus:
\begin{equation}
\label{eq:pairCorrS2}
C(r)=C(0)-\frac12D(r).
\end{equation}

We consider the first term in equation~\eqref{eq:cgSlip}, which we call the \textit{line contribution} $\left\langle|\mathbf V|^2\right\rangle$. From the definition of \(\mathbf V\), we get:
\begin{equation}
\begin{aligned}
\left\langle|\mathbf V|^2\right\rangle
&=
\frac1{c^2}
\int_{-c/2}^{c/2}
\int_{-c/2}^{c/2}
\left\langle
\mathbf u(\mathbf X_0+s\mathbf p)
\cdot
\mathbf u(\mathbf X_0+s'\mathbf p)
\right\rangle 
ds\,ds' =\\& =\frac1{c^2} \int_{-c/2}^{c/2}
\int_{-c/2}^{c/2} C(|s-s'|)\,ds\,ds'.
\end{aligned}
\end{equation}
where $r=|s-s'|$. Now we plug in equation~\eqref{eq:pairCorrS2} and we obtain:
\begin{equation}
\label{eq:lineTermIntermediate}
\left\langle|\mathbf V|^2\right\rangle = C(0) - \frac{1}{2c^2} \int_{-c/2}^{c/2} \int_{-c/2}^{c/2} D(|s-s'|)\,ds\,ds',   
\end{equation}
and, by using the triangular integration, we obtain:
\begin{equation}
\label{eq:lineTerm}
\left\langle|\mathbf V|^2\right\rangle = C(0) - \frac{1}{c^2} \int_{0}^{c} (c-r) D(r)\,ds,   
\end{equation}

We consider now the second term in equation~\eqref{eq:cgSlip}, which we call the \textit{sphere contribution} $\left\langle|\mathbf U|^2\right\rangle$. From the definition of \(\mathbf U\), in line with the \textit{line contribution} calculation, we get:
\begin{equation}
\begin{aligned}
\left\langle|\mathbf U|^2\right\rangle
&=
\frac1{B^2}
\int_{|\mathbf r_1|<c/2}
\int_{|\mathbf r_2|<c/2}
\left\langle
\mathbf u(\mathbf r_1)
\cdot
\mathbf u(\mathbf r_2)
\right\rangle 
\,d^3r_1\,d^3r_2 =\\& =\frac1{B^2}
\int_{|\mathbf r_1|<c/2}
\int_{|\mathbf r_2|<c/2} C(|\mathbf r_1-\mathbf r_2|) \,d^3r_1\,d^3r_2.
\end{aligned}
\end{equation}
And using again equation~\eqref{eq:pairCorrS2}, we obtain:
\begin{equation}
\left\langle|\mathbf U|^2\right\rangle
=
C(0) - \frac1{2B^2}
\int_{|\mathbf r_1|<c/2}\int_{|\mathbf r_2|<c/2}
D(|\mathbf r_1-\mathbf r_2|)
\,d^3r_1d^3r_2.
\end{equation}
We now reduce this to an integral over the separation $r = |\mathbf r_1-\mathbf r_2|$. This is done by using the normalized probability density of pair separations (see \citep{tu2002random}:
\begin{equation}
P_{SS}(r)
=
\frac{24r^2}{c^3}
\left[
1-\frac{3r}{2c}
+\frac{r^3}{2c^3}
\right].
\end{equation}
so that the integral reduces to:
\begin{equation}
\label{eq:sphereTerm}
\left\langle|\mathbf U|^2\right\rangle= C(0) - \frac12
\int_0^c
P_{SS}(r)D(r)\,dr.
\end{equation}

We finally consider the third term in equation~\eqref{eq:cgSlip}, which we call the \textit{line-sphere contribution} $-2\left\langle\boldsymbol{V}\cdot\boldsymbol{U}\right\rangle$. From the definition of \(\mathbf V\) and \(\mathbf U\), we get:
\begin{equation}
\begin{aligned}
-2\left\langle
\mathbf V\cdot\mathbf U
\right\rangle 
&=
-2\frac1{c\,B}
\int_{-c/2}^{c/2}
\int_{|\mathbf r|<c/2}
\left\langle
\mathbf u(\mathbf X_0+\mathbf r)
\cdot
\mathbf u(\mathbf X_0+s\mathbf p)
\right\rangle \,d^3r\,ds
=\\&=
-\frac2{c\,B}
\int_{-c/2}^{c/2}
\int_{|\mathbf r|<c/2} C(|s\mathbf p-\mathbf r|) \,d^3r\,ds
\end{aligned}
\end{equation}
By plugging in again \eqref{eq:pairCorrS2}, we obtain:
\begin{equation}
\label{eq:lineSphereTerm}
-2\left\langle
\mathbf V\cdot\mathbf U
\right\rangle = -2C(0) + \frac1{c\,B}
\int_{-c/2}^{c/2}
\int_{|\mathbf r|<c/2} D(|s\mathbf p-\mathbf r|) \,d^3r\,ds
\end{equation}
By combining equations~\eqref{eq:lineTerm}, \eqref{eq:sphereTerm}, and \eqref{eq:lineSphereTerm} in \eqref{eq:cgSlip} we obtain:
\begin{equation}
\label{eq:cgSlipIntermediate}
\begin{aligned}
\left\langle|\boldsymbol{W}|^2\right\rangle={}&
-\frac{1}{c^2} \int_0^c (c-r)D(r)\,dr
-\frac{12}{c^3} \int_0^c r^2 \left[ 1-\frac{3r}{2c}+\frac{r^3}{2c^3} \right] D(r)\,dr \\
&+ \frac{1}{c B} \int_{-c/2}^{c/2}
\int_{|\mathbf r|<c/2} D(|s\mathbf p-\mathbf r|)\,d^3r\,ds.
\end{aligned}
\end{equation}

We now assume random alignment in order to use the unbiased Kolmogorov scaling. In this context, the second-order structure function with modulus reads:
\begin{equation}
\label{eq:SFtotal}
D(r) =
\left\langle
|\mathbf u(\mathbf x+\mathbf r)-\mathbf u(\mathbf x)|^2
\right\rangle =
D_{\parallel}+D_{\perp} = \frac{11}{3}
C_2(\varepsilon r)^{2/3}.
\end{equation}
We plug in the Kolmogorov scaling provided by equation~\eqref{eq:SFtotal}. The first two are trivial power-law integrals, while the third (the one coming from the \textit{line-sphere} term) requires more calculations. Indeed, by plugging equation~\eqref{eq:SFtotal} into the third integral, we can rewrite it as follows:
\begin{equation}
\frac{1}{c B} \int_{-c/2}^{c/2} \int_{|\mathbf r|<c/2} D(|s\mathbf p-\mathbf r|)\,d^3r\,ds
=
\frac{11}{3} C_2 \, c_{LS} \, (\varepsilon c)^{2/3},
\end{equation}
where:
\begin{equation}
c_{LS} = \frac{1}{c^{5/3} B} \int_{-c/2}^{c/2} \int_{|\mathbf r|<c/2}  |s\mathbf p-\mathbf r|^{2/3} \,d^3r\,ds
\end{equation}
is a purely geometrical coefficient that can be computed using a transformation to spherical coordinates. We provide here the analytical result directly, which is:
\begin{equation}
\begin{aligned}
c_{LS}
=&
\frac{27}{224\,2^{2/3}} \Bigg\{ \frac{2097}{385}2^{2/3}
+
\ln(2^{1/3}-1)\\
&-
\frac12 \ln\!\left( 1+2^{1/3}+2^{2/3} \right) \\
&+
\sqrt3 \left[ \tan^{-1} \left( \frac{1+2\,2^{1/3}}{\sqrt3} \right) - \frac{\pi}{6} \right] \Bigg\},
\end{aligned}
\end{equation}
which is approximately equal to $0.58$. Finally, the sum of the three terms leads to:
\begin{equation}
\label{eq:cgSlipPred}
\left\langle|\boldsymbol{W}|^2\right\rangle = \left[\frac{11}{3}c_{LS} - \frac{111}{56}\right] C_{2} \left( \varepsilon c \right)^{2/3}
\end{equation}

The pre-factor magnitude (excluding $C_2$) is $\approx 0.14$. This analysis shows that SBT fibers slip over the coarse-grained velocity field with Kolmogorov scaling and a pre-factor of order $O(0.1)$.

\begin{figure}
\centering
\includegraphics[width=.46\textwidth]{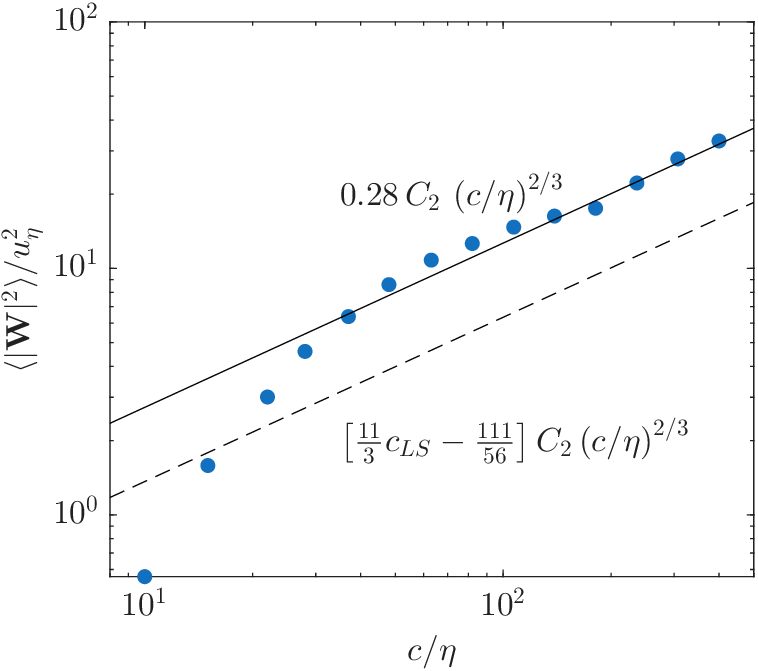}\qquad
\caption{Coarse-grained slip velocity variance, defined in equation~\eqref{eq:cgSlip}, as a function of the fiber length $c$. The dashed line represents the theoretical prediction of equation~\eqref{eq:cgSlipPred}, while the solid line represents the prefactor obtained from the data. The blue circles are the data from the SBT simulation.}
\label{fig:cgSlip}
\end{figure}

To study the scaling of the coarse-grained slip velocity, we averaged the flow velocity over 32 points randomly distributed in a sphere centered at the fiber center of mass for each fiber length and several instances. Selecting 32 randomly distributed points aims to mimic 3D-PTV experiments, where the flow velocity is known discretely at the tracers' locations. For each length, we considered all fibers in the dataset, but downsampled time by a factor of ten to reduce the data extraction load. We analyze the variance of the coarse-grained slip velocity, as defined in equation~\eqref{eq:cgSlip}. Figure~\ref{fig:cgSlip} shows that this quantity exhibits inertial-range asymptotic scaling à la Kolmogorov, consistent with the theoretical prediction of equation~\eqref{eq:cgSlipPred}. The analytical estimate of the coefficient ($0.14$) underpredicts the DNS results by a factor of $\approx 2$. Part of this discrepancy may arise from estimating the spherical average using only 32 random points. The estimated average velocity fluctuates around the exact volume average, and these fluctuations contribute positively when the slip velocity is squared. For $N$ independent points distributed uniformly within the sphere, the resulting additional contribution to the mean-square slip is $81C_2(\varepsilon c)^{2/3}/(70N)$, under the same Kolmogorov assumptions used in the theoretical calculation. For $N=32$, the predicted prefactor multiplying $C_2(\varepsilon c)^{2/3}$ therefore increases from $0.1469$ to $0.1831$.

The remaining discrepancy (between the value $0.1831$ accounting for the finite sampling correction, and the real value $0.28$) is not unexpected, since the theoretical prefactor relies on unconditioned velocity-increment statistics, while SBT fibers are known to manifest preferential orientation with the local flow topology at multi-scales, which can bias the perceived velocity increments \citep{pujara2019scale}. In particular, since this prefactor comes from the difference of two coarse-grained quantities, its numerical value is highly sensitive to the exact value of $c_{LS}$: analytically, we get $c_{LS} \approx 0.58$, which yields $\approx 0.1831$ for the corrected prefactor; the observed value $0.28$ corresponds to $c_{LS} = 0.6071$, which is $5\%$ above the analytical prediction.

\section{Effect of the fiber preferential alignment on the slip variance prefactor}
\label{sec:appAlignmentsEffect}

To support the hypothesis that preferential fiber alignment causes the discrepancy between the prefactors predicted by theory and those measured in simulations, we compute the ratio of the longitudinal to transverse second-order moments of the local slip, as in figure~\ref{fig:moments}, for randomly oriented fibers. To isolate the effect of orientation from possible contributions due to preferential sampling of the flow, we construct this dataset from the original SBT trajectories as follows. Every 100 time steps, we retain each fiber's position from the original simulation, assign it a random orientation, and compute the corresponding local slip velocity. We discretize the line with $ds=\eta$, as for the SBT computation.

\begin{figure*}
\centering
\includegraphics[width=.46\textwidth]{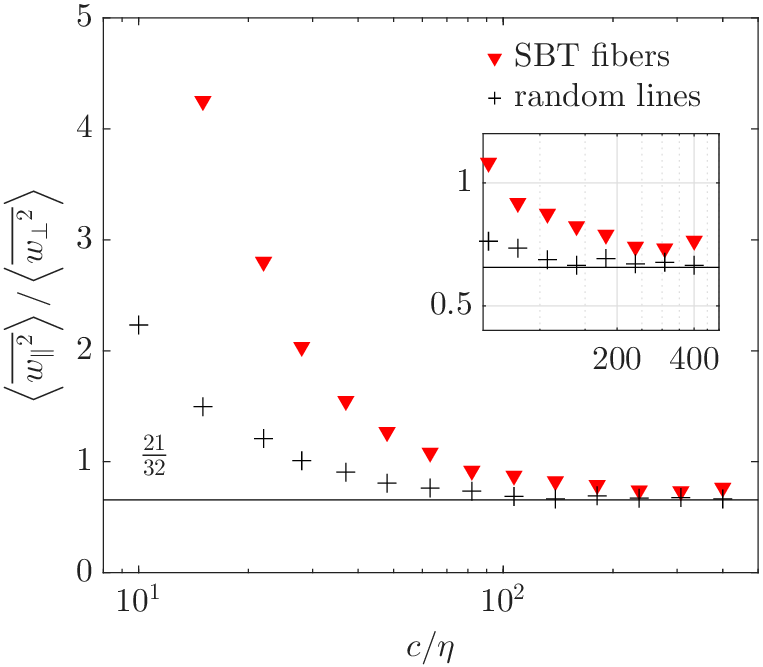}
\caption{Ratio of the longitudinal and transverse second-order moments: comparison between the SBT simulation and randomly oriented fibers on the same trajectories; the horizontal dashed line indicates the theoretical value of $21/32$, obtained under the hypothesis of random orientation; the inset is a zoom-in on the large-$c$ portion of the data to highlight the mismatch.}
\label{fig:momentsRandom}
\end{figure*}